\documentclass[
reprint,
superscriptaddress,
amsmath,amssymb,
aps,
prl
]{revtex4-2}

\usepackage{graphicx}
\usepackage{dcolumn}
\usepackage{bm}
\usepackage[colorlinks=true,citecolor=blue,linkcolor=blue,urlcolor=blue]{hyperref}

\begin{document}

\title{Photonic Chern-Dirac cavity}

\author{Jing Li}
\thanks{These authors contributed equally to this work.}
\affiliation{School of Science and Engineering, The Chinese University of Hong Kong (Shenzhen), Longgang, Shenzhen, Guangdong, 518172, China}

\author{Zhengting Wu}
\thanks{These authors contributed equally to this work.}
\affiliation{State Key Laboratory of Optical Fiber and Cable Manufacture Technology, Department of Electronic and Electrical Engineering, Guangdong Key Laboratory of Integrated Optoelectronics Intellisense, Southern University of Science and Technology, Shenzhen, 518055, China}

\author{Huichang Li}
\thanks{These authors contributed equally to this work.}
\affiliation{State Key Laboratory of Optical Fiber and Cable Manufacture Technology, Department of Electronic and Electrical Engineering, Guangdong Key Laboratory of Integrated Optoelectronics Intellisense, Southern University of Science and Technology, Shenzhen, 518055, China}

\author{Aodong Li}
\affiliation{School of Science and Engineering, The Chinese University of Hong Kong (Shenzhen), Longgang, Shenzhen, Guangdong, 518172, China}

\author{Tao Xiao}
\affiliation{School of Science and Engineering, The Chinese University of Hong Kong (Shenzhen), Longgang, Shenzhen, Guangdong, 518172, China}

\author{Jun Guan}
\affiliation{School of Science and Engineering, The Chinese University of Hong Kong (Shenzhen), Longgang, Shenzhen, Guangdong, 518172, China}

\author{Xiaolu Zhuo}
\affiliation{School of Science and Engineering, The Chinese University of Hong Kong (Shenzhen), Longgang, Shenzhen, Guangdong, 518172, China}

\author{Haoran Xue}
\affiliation{Department of Physics, The Chinese University of Hong Kong, Hong Kong, 999077, China}

\author{Zhen Gao}
\email[]{gaoz@sustech.edu.cn}
\affiliation{State Key Laboratory of Optical Fiber and Cable Manufacture Technology, Department of Electronic and Electrical Engineering, Guangdong Key Laboratory of Integrated Optoelectronics Intellisense, Southern University of Science and Technology, Shenzhen, 518055, China}

\author{Biye Xie}
\email[]{xiebiye@cuhk.edu.cn}
\affiliation{School of Science and Engineering, The Chinese University of Hong Kong (Shenzhen), Longgang, Shenzhen, Guangdong, 518172, China}

\begin{abstract}
Topological phases enable robust wave transport through bulk-boundary correspondence, but their functionalities are typically confined to lower-dimensional boundary states. Dirac cavities provide spatially extended bulk modes, yet these modes are usually standing-wave, degenerate, and lack intrinsic chirality. Here we show that the chirality of a Chern edge state can be imprinted onto such extended modes. In a photonic Chern--Dirac cavity, a chiral edge state circulating along the interior boundary of a Chern insulator hybridizes with the degenerate dipolar and quadrupolar modes of an embedded Dirac-cone region. This hybridization lifts the mode degeneracy and selects a definite handedness, converting standing-wave modes into non-degenerate vortex eigenstates carrying quantized orbital angular momentum. The resulting modes exhibit coherent phase windings across an $11\times11$-unit-cell cavity interior. Realizing the cavity in microwave photonic crystals, we use near-field scanning to map the complex fields and resolve the predicted $2\pi$ and $4\pi$ phase windings. Our work establishes a route to large-area vortical photonics and chiral on-chip photonic devices.
\end{abstract}

\maketitle

\noindent\emph{Introduction.---}
Topological phases of matter have fundamentally reshaped our understanding of band theory and wave dynamics, offering not only robust but also unprecedentedly diverse ways for controlling electrons, light, and sound~\cite{hasan2010colloquium,ozawa2019topological,xue2022topological,xie2021higher,li2026tight}. In photonics, band topology has been widely used to create protected boundary modes at interfaces between distinct phases, enabling diverse functionalities from unidirectional waveguides~\cite{rechtsman2013photonic,blanco2016topological} to vortex cavities~\cite{gao2020dirac,liu2024high,hwang2024vortex,yan2025topological,hu2025topological} and topological lasers~\cite{bandres2018topological,shao2020high,zhang2020tunable,dikopoltsev2021topological,yang2022topological,chen2025observation}. However, it also imposes an intrinsic dimensional constraint: topological functionalities are typically confined to boundaries of reduced dimensionality, such as one-dimensional (1D) edges or zero-dimensional (0D) corners, while the two-dimensional (2D) bulk mainly serves to define the topological invariant. The usable modal footprint is thus a small fraction of the device. This raises the question of whether the chirality of a chiral edge state (CES) can be transferred into the extended 2D interior, allowing the bulk itself to host a chiral, large-area mode rather than confining waves to a boundary.

Dirac-cone photonic crystals provide a promising starting point for this goal. Near the Dirac-point frequency, finite Dirac-cone regions support spatially extended bulk states whose phases remain coherent across large interior areas, including dipolar and quadrupolar modes that form what we call Dirac-cavity modes~\cite{contractor2022scalable}. Unlike topological modes pinned to an edge or a corner, these modes occupy the full 2D interior, making the Dirac cavity a natural arena for large-area modal engineering. On their own, however, Dirac cavities cannot host a chiral eigenstate. The $x$- and $y$-mirror symmetries keep the dipolar (and quadrupolar) modes degenerate, so each eigenmode is a standing-wave and does not possess a preferred circulation direction. Recent heterostructures combining topological photonic crystals with Dirac-like media~\cite{wang2021topological,li2025symmetry,wang2025three} have extended one-way transport or boundary localization to larger spatial scales. Yet the resulting states are mainly propagating or boundary-bound modes, rather than non-degenerate vortex eigenstates of a closed cavity with quantized azimuthal phase winding. The central challenge is therefore to identify a mechanism that can imprint a definite handedness onto the extended modes of a Dirac cavity and convert degenerate standing-wave states into non-degenerate large-area vortex eigenmodes.

Here, we theoretically and experimentally demonstrate a photonic Chern-Dirac cavity (CDC) in photonic crystals, which transfers topological chirality from 1D boundaries to 2D interiors. Specifically, a CES of a Chern insulator (CI)~\cite{wang2009observation} hybridizes with the spatially extended dipolar and quadrupolar modes of a Dirac-cone material (DM)~\cite{contractor2022scalable,wang2021topological,li2025symmetry,huang2011dirac}, lifting the symmetry-protected degeneracy of the cavity modes. As a result, symmetry-derived standing-wave bulk states are converted into a discrete set of non-degenerate large-area vortex eigenmodes that extend over an $11\times11$-unit-cell area (see Fig.~1(a),~(b)). Unlike conventional wavefront-shaping metasurfaces~\cite{ren2019metasurface,gao2025discontinuous,gao2025topology}, which encode orbital angular momentum only in the radiated wavefront, our platform hosts a bulk-extended vortex as an intrinsic eigenmode of the hybridized cavity. The vortex is therefore not merely projected into the far field but can participate in cavity physics.

As intrinsic eigenmodes of the CDC, the resulting vortex states remain robust because they originate from spatially extended Dirac-cavity modes while acquiring handedness from the chiral edge channel. Consequently, they retain large-area phase coherence under cavity-shape deformations, cavity-size variations, and symmetry-preserving perturbations. We realize the CDC in microwave photonic crystals and use near-field scanning to map the complex out-of-plane field, resolving the dipolar and quadrupolar vortex profiles together with their $2\pi$ and $4\pi$ phase windings in the cavity interior. Our work establishes a new paradigm of topological cavities that marries topological physics with macroscopic orbital angular momentum (OAM) engineering, opening routes to ultra-large-scale vortex lasers, robust OAM multiplexing and topological control of structured light in scalable photonic systems.

\begin{figure}
    \includegraphics[width=0.5\textwidth]{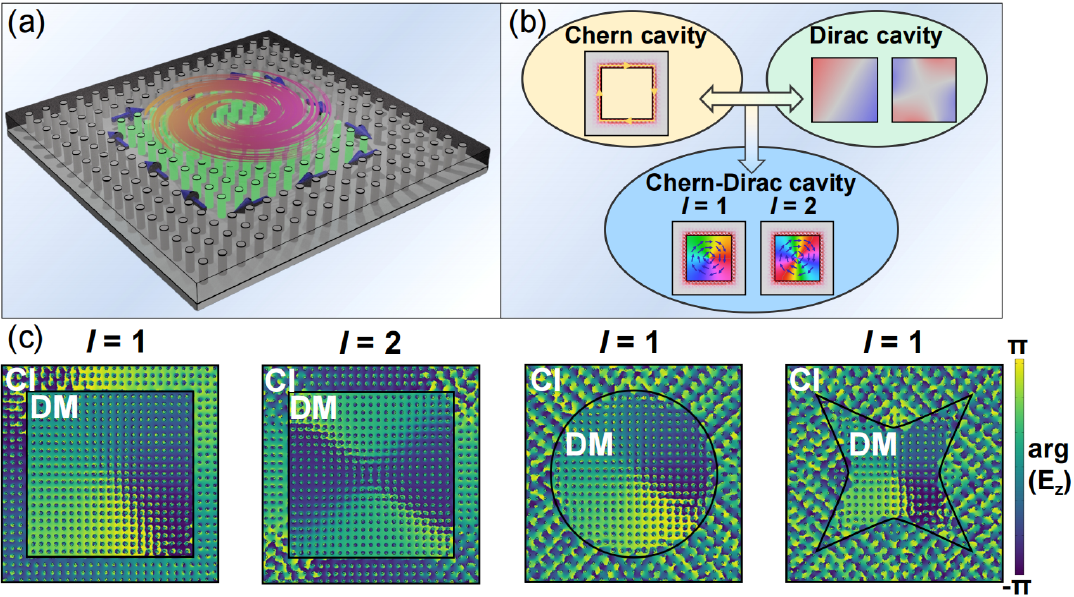}
    \caption{Photonic Chern--Dirac cavity supports large-area vortex modes. (a) Schematic of the photonic Chern--Dirac cavity (CDC), consisting of a finite DM material (green cylinders) embedded in a photonic CI (gray cylinders). The CDC supports vortex modes that extend across the cavity interior. (b) Conceptual mechanism of the CDC. A chiral edge state (CES) of the Chern cavity (yellow region) hybridizes with the spatially extended dipolar and quadrupolar modes of the Dirac cavity (green region), producing non-degenerate bulk vortex states with $l=1$ and $l=2$ (blue region). (c) Representative simulated phase maps $\arg(E_z)$ showing that the vortex eigenmodes remain spatially extended across the cavity area in distinct geometries.\label{fig1}}
\end{figure}

\begin{figure*}
    \includegraphics[width=1\textwidth]{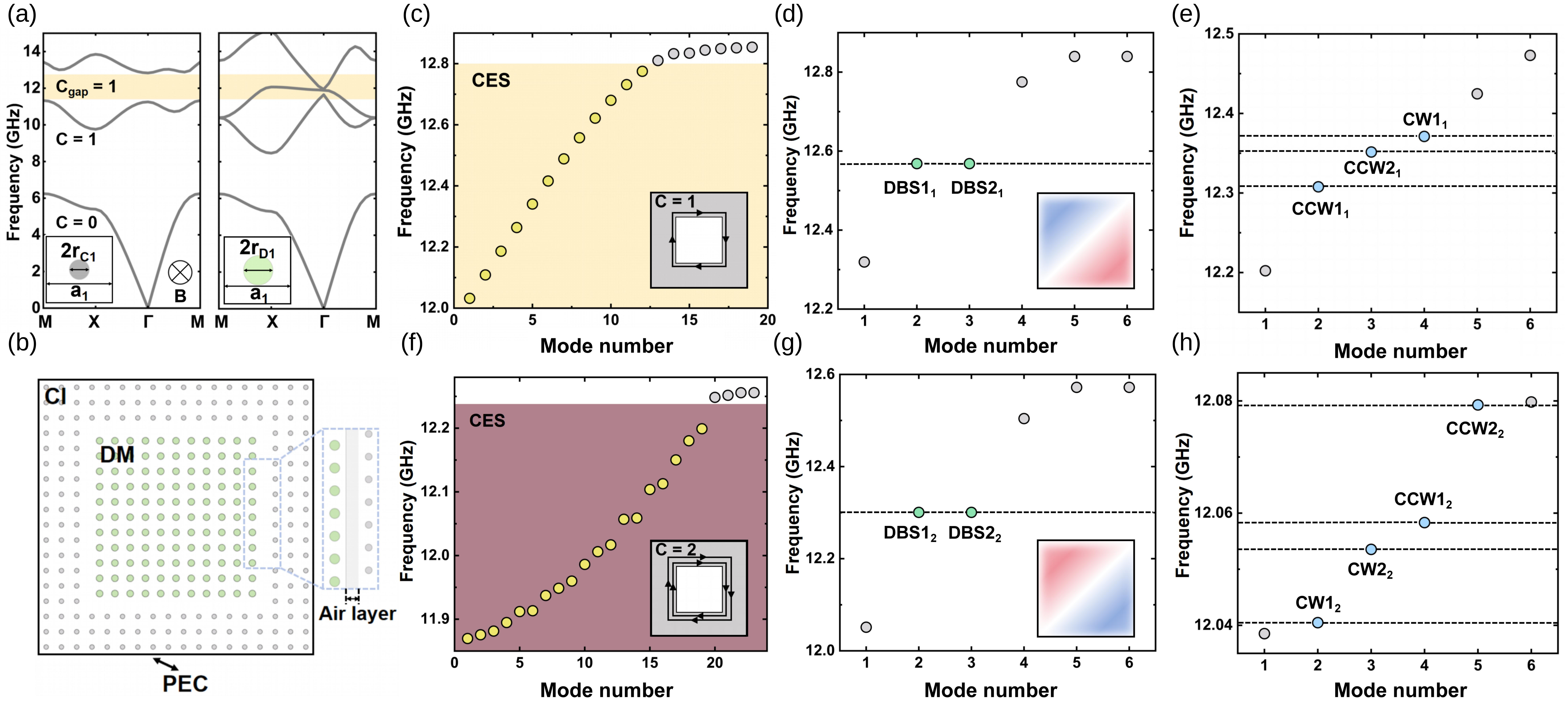}
    \caption{Design of CDC with different bulk Chern numbers. (a) Bulk band structures of the CI and DM. The CI supports a topological bandgap, whereas the DM supports a Dirac-point at $\Gamma$. Insets show the unit-cell geometries used in the simulations ($a=15$~mm). The CI unit cell contains a YIG rod of radius $r_{C1}=2.25$~mm, and the DM unit cell contains a dielectric rod of radius $r_{D1}=3.3$~mm. (b) The CDC heterostructure, in which an $11\times11$ DM region is surrounded by three CI layers, separated by an air layer of width $0.5a$, and confined by PEC boundaries. (c, f) Eigenfrequencies of finite CIs with $C=1$ (c) and $C=2$ (f) plotted versus mode number. Colored regions indicate the corresponding bandgap frequency windows. Insets schematically indicate one and two CESs, respectively. (d, g) Eigenfrequency spectra of the finite DM, highlighting the degenerate dipolar bulk-state pair (DBS$_1$/DBS$_2$) near the Dirac-point frequency (green markers). Insets show schematic dipolar field profiles. (e, h) Eigenmode spectra of the CDC after CI--DM hybridization. Three non-degenerate vortex modes appear for $C=1$ (e), whereas four appear for $C=2$ (h). The subscripts of DBS$_n$/QBS$_n$ and CW$_n$/CCW$_n$ indicate the Chern number $C=n$ of the CI band participating in the hybridization.\label{fig2}}
\end{figure*}
 
\noindent\emph{Design and realization of the CDC.---}
To realize a photonic CDC, we consider a heterostructure composed of a gyromagnetic CI and a dielectric DM with $C_4$ rotational symmetry; the main structural parameters are $a=15$~mm, $r_{C1}=2.25$~mm, and $r_{D1}=3.3$~mm (Fig.~2(a)), with further material and numerical details given in Sec.~S1 of the Supplemental Material (SM)~\cite{SM}. Their bulk band structures are shown in Fig.~2(a). Under an out-of-plane magnetic bias of approximately $140$~mT, the time-reversal ($\mathcal{T}$) symmetry in the $C=1$ CI is broken~\cite{wang2009observation}, which opens a complete topologically nontrivial bandgap ranging from 11.4~GHz to 12.8~GHz with Chern number $C=1$ (Fig.~2(a)) (see Sec.~S1 of the SM~\cite{SM}). In the DM, by finely tuning the geometric parameters of dielectric rods, we realize a linear Dirac cone dispersion at the $\Gamma$ point of the Brillouin zone (Fig.~2(a)). We then consider a heterostructure consisting of an $11\times11$ DM region surrounded by a three-layer CI, separated by an air layer of width $0.5a$ (where $a$ is the lattice constant), and confined by perfect electric conductor (PEC) boundaries (Fig.~2(b)).

For an open boundary of the CI (no matter whether it is an outer or interior boundary)~\cite{ozawa2019topological}, bulk-boundary correspondence supports a gapless CES that propagates unidirectionally along the boundary and decays exponentially into the bulk. In a finite-size CI with broken $\mathcal{T}$ symmetry, the CES spectrum becomes discretized into cavity--boundary modes due to the standing-wave condition along the boundary. For $C=1$, there is a single chiral edge channel~\cite{wang2009observation} (see Fig.~2(c)). (In our finite-structure calculations we focus on the CES modes associated with the interior boundary and exclude modes localized at the outer boundary and thus do not present them in Fig.~2--4.)

For the DM, as analyzed in Huang~\emph{et al.}~\cite{huang2011dirac}, around the gapless point of DM, the material is effectively an ENZ medium. In a finite DM region, the Dirac-point frequency supports a discrete eigenstate with a uniform and spatially extended field distribution~\cite{contractor2022scalable,huang2011dirac,liberal2017near}. Slightly away from the Dirac-point, large-area dipolar and quadrupolar bulk states emerge, which we denote by DBSs and QBSs, respectively (see Fig.~2(d) for example). Owing to the $x$- and $y$-mirror symmetries, these DBSs and QBSs are twofold degenerate at each frequency, corresponding to two orthogonal standing-wave basis states (for example, $p_x$ and $p_y$ for dipolar modes).

When the CI is coupled to the DM, the CES hybridizes with the DBSs (or QBSs), generating non-degenerate vortex states with OAM $l=1$ (or $l=2$ at different frequencies). For $C=1$, the hybridization between a CES and the DBSs yields three non-degenerate vortex modes, which we label by their vorticities ($\mathrm{CCW}_{1}^{1}$, $\mathrm{CCW}_{1}^{2}$, and $\mathrm{CW}_{1}^{1}$) in the eigenmode spectrum (Fig.~2(e)). To distinguish the $C=1$ case from the $C=2$ case, we here use the subscript 1 for the relevant bulk and vortex states, indicating the Chern number of the CI band involved in the hybridization. Moreover, these vortex states possess several unique physical features. First, because they originate from the DBSs in DM, the resulting vortex eigenmodes remain robust against cavity-geometry deformations (see Sec.~S5 of the SM~\cite{SM}). Second, these vortex states also remain close to the gapless Dirac-point frequency, and their frequencies are only weakly dependent on the cavity size, with small drifts arising from finite-size discretization effects~\cite{li2025symmetry} (see the detailed discussion in Sec.~S6 of the SM~\cite{SM}).

The effect of topology is more evident when the CI is tuned to $C=2$~\cite{skirlo2015experimental}. In a finite-size $C=2$ CI, the interior boundary supports two chiral edge channels, leading to a more closely spaced discretized spectrum of CES modes (Fig.~2(f)). By again tuning the DM parameters, we obtain a twofold-degenerate pair of DBS modes (Fig.~2(g)). In the coupled heterostructure, two CES channels hybridize with the DBSs and produce four non-degenerate vortex states with opposite vorticities ($\mathrm{CW}_{2}^{1}$, $\mathrm{CW}_{2}^{2}$, $\mathrm{CCW}_{2}^{1}$, $\mathrm{CCW}_{2}^{2}$), as shown in Fig.~2(h). The difference between the $C=1$ and $C=2$ CDCs can be understood from the number of resonant CES branches involved in the CI--DM hybridization. One CES branch hybridizing with the twofold-degenerate DBS basis produces three hybridized vortex eigenmodes, whereas two CES branches hybridizing with the same DBS basis yield four non-degenerate vortex eigenmodes. The resulting spectral splitting therefore follows from the enlarged hybridized modal space and the lifting of the degenerate DBSs, as detailed for the $C=2$ CDC in Sec.~S4 of SM~\cite{SM}.

\begin{figure*}
    \includegraphics[width=1\textwidth]{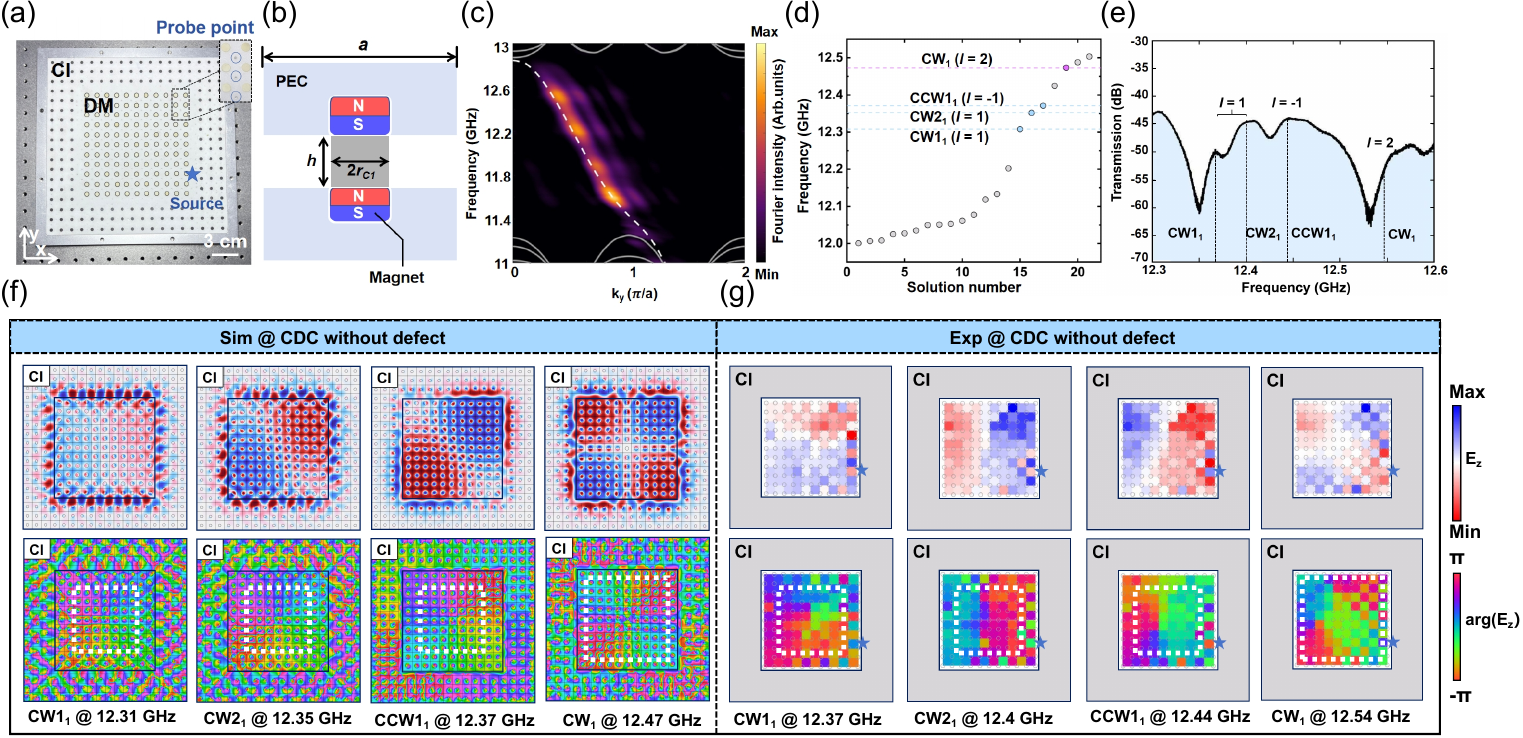}
    \caption{Experimental demonstration of the $C=1$ CDC. (a) Photograph of the fabricated CDC sample, consisting of an $11\times11$ DM region surrounded by a three-layer CI. The source antenna (star) and the $10\times10$ probe grid are indicated. (b) CI unit cell with lattice constant $a=15$~mm. A YIG rod of height $h=3.2$~mm and radius $r_{C1}=2.25$~mm is sandwiched between two permanent magnets embedded in the aluminum plates. (c) Measured projected dispersion along the CI boundary. The white dashed and grey curves denote the simulated CES dispersion and projected bulk bands, respectively. (d) Simulated eigenfrequency spectrum of the CDC, with $l=1$ and $l=2$ vortex states marked by blue and pink circles, respectively. (e) Measured transmission spectra of the CDC states, showing four non-degenerate vortex resonant peaks. (f,g) Simulated (f) and measured (g) electric field distributions (top row) and phases (bottom row) for four vortex modes in the CDC without defect. The measured phase windings agree with the simulated dipolar and quadrupolar vortex patterns.\label{fig3}}
\end{figure*}

\noindent\emph{Experimental realization of a CDC with $C=1$.---}
We next test the three key experimental signatures of the CDC: the existence of the CES, the degeneracy lifting of the bulk vortex modes, and their quantized phase winding in the cavity interior. To this end, we fabricate the CDC using yttrium iron garnet (YIG) and alumina cylinders sandwiched between two parallel aluminum plates (Fig.~3(a),(b)). Two electric dipole antennas connected to a vector network analyzer serve as source and probe, respectively, with their locations indicated in Fig.~3(a). To resolve the modal phase structure inside the cavity, we perform near-field scanning on a $10\times10$ probe grid covering the DM region and record the complex out-of-plane electric field $E_z$ at each point. Each YIG cylinder is biased by a pair of permanent magnets embedded in the top and bottom plates, providing a uniform out-of-plane magnetic field that breaks $\mathcal{T}$-symmetry (Fig.~3(b)); see Sec.~S1 of the SM for fabrication and measurement details~\cite{SM}.

We first experimentally characterize the existence of CESs in the CI by measuring the projected band structure along the boundary. The measured dispersion shows CESs spanning the bulk bandgap from 11.5~GHz to 12.8~GHz (Fig.~3(c)). We then characterize the cavity modes in the CDC. The simulated eigenfrequency spectrum in Fig.~3(d) shows four non-degenerate vortex modes: two CW$_1$ modes with $l=1$ at 12.31~GHz and 12.35~GHz, one CCW$_1$ mode with $l=-1$ at 12.37~GHz, and one CW$_1$ mode with $l=2$ at 12.47~GHz. To experimentally confirm these results, we conduct transmission measurements that show four resonant peaks around 12.37~GHz, 12.40~GHz, 12.44~GHz and 12.54~GHz (Fig.~3(e)). A slight frequency offset between simulations and experiments is expected due to fabrication tolerances and non-ideal material parameters and magnetic-bias conditions. Importantly, the mode count and spectral ordering are the key identification criteria, which we further corroborate by near-field amplitude/phase matching.

To further characterize these vortex modes, we perform near-field scanning to map the out-of-plane electric field $E_z$ across the cavity region. The simulated results in Fig.~3(f) and the measured results in Fig.~3(g) both show dipolar and quadrupolar field profiles. Their phase maps exhibit a $2\pi$ winding for the $l=\pm1$ modes, and a $4\pi$ winding for the $l=\pm2$ mode. Quantitatively, along the white closed loop $C$ marked in Fig.~3(g), we calculate the accumulated phase winding $\Delta\Phi(C)=\sum_j \mathrm{Arg}\!\left[E_z(\mathbf{r}_{j+1})E_z^*(\mathbf{r}_j)\right]$, where $\{\mathbf{r}_j\}$ denote the discrete sampling points taken successively along $C$, and obtain the topological charge as $l=\Delta\Phi(C)/(2\pi)$ (the loop is chosen to enclose the main vortex region and to avoid low-amplitude areas, so that the phase remains well defined along the contour; more details are provided in Sec.~S1 of SM~\cite{SM}). These experimental results are consistent with the simulated mode profiles and phase windings, confirming the existence of bulk-extended, non-degenerate vortex modes in the CDC.

\noindent\emph{Discussion.---}
In summary, we have theoretically predicted and experimentally demonstrated a photonic CDC that supports large-area 2D vortex eigenmodes through CI--DM hybridization. In this architecture, chirality inherited from the CI lifts the symmetry-protected degeneracy of the extended Dirac-cavity modes and converts them into non-degenerate macroscopic vortex states, thereby transferring topological functionality from lower-dimensional boundaries into the cavity interior~\cite{ozawa2019topological,xue2022topological,wang2009observation}. Because the CI phase transition is controlled by the external magnetic fields applied to the YIG rods, the vortex states could, in principle, be switched on and off by tuning the field strength. Field reversal changes the sign of the Chern number and reverses the CES circulation, which should in turn reverse the handedness of the hybridized bulk vortices, thereby providing a direct route to field-controlled chirality in a macroscopic mode. Together with the demonstration of $\mathcal{T}$-symmetry-broken photonic crystals in the near-infrared regime~\cite{bahari2017nonreciprocal}, our results suggest that the CDC mechanism may be extended beyond microwave systems. Its non-degenerate and spatially extended vortex eigenmodes may provide a route toward large-area OAM lasers by supporting phase-coherent vortex lasing while mitigating mode competition and spatial hole burning~\cite{bandres2018topological,bahari2021photonic,forbes2024orbital}.

Looking ahead, the CDC framework could, in principle, be generalized to 3D photonic architectures. Recent advances indicate that 3D photonic crystals can host arbitrarily oriented CESs~\cite{liu2022topological,liu2025photonic}, support large-volume nonreciprocal topological transport~\cite{wang2025three}, and enable multidirectional vortex emission in maser platforms~\cite{qin2025topological}. Taken together with the CDC concept, these developments may open a route from 2D bulk vortices to 3D large-area vectorial eigenmodes, potentially extending to $SU(2)$--structured states. Although our experimental demonstration is implemented in the microwave regime, the underlying hybridization principle is general and may also inspire analogues in acoustic~\cite{xue2022topological}, mechanical~\cite{ma2019topological}, and electronic systems~\cite{lee2018topolectrical}.

\noindent\emph{Acknowledgements.---}
We thank B. C. Xu and Hsun-Chi Chan for valuable discussions. We acknowledge funding from the National Key R\&D Program of China (Grant No. 2025YFA1412300 and 2023YFA1407700), the National Natural Science Foundation of China (Grant No. 62475225, 12404187, 62361166627, and 62375118), Guangdong Basic and Applied Basic Research Foundation (Grant No. 2024A1515012031 and 2024A1515012770), Shenzhen Science and Technology Innovation Commission (Grant No. JCYJ20240813113619025 and 20230802205352003), and High-level Special Funds (Grant No. G03034K004).

\bibliographystyle{apsrev4-2}
\bibliography{CDC_refs}

@article{hasan2010colloquium,
	title={Colloquium: topological insulators},
	author={Hasan, M Zahid and Kane, Charles L},
	journal={Reviews of Modern Physics},
	volume={82},
	number={4},
	pages={3045--3067},
	year={2010},
	publisher={APS}
}

@article{ozawa2019topological,
	title={Topological photonics},
	author={Ozawa, Tomoki and Price, Hannah M and Amo, Alberto and Goldman, Nathan and Hafezi, Mohammad and Lu, Ling and Rechtsman, Mikael C and Schuster, David and Simon, Jonathan and Zilberberg, Oded and others},
	journal={Reviews of Modern Physics},
	volume={91},
	number={1},
	pages={015006},
	year={2019},
	publisher={APS}
}

@article{xue2022topological,
	title={Topological acoustics},
	author={Xue, Haoran and Yang, Yihao and Zhang, Baile},
	journal={Nature Reviews Materials},
	volume={7},
	number={12},
	pages={974--990},
	year={2022},
	publisher={Nature Publishing Group UK London}
}

@article{xie2021higher,
	title={Higher-order band topology},
	author={Xie, Biye and Wang, Hai-Xiao and Zhang, Xiujuan and Zhan, Peng and Jiang, Jian-Hua and Lu, Minghui and Chen, Yanfeng},
	journal={Nature Reviews Physics},
	volume={3},
	number={7},
	pages={520--532},
	year={2021},
	publisher={Nature Publishing Group UK London}
}

@article{li2026tight,
	title={Tight-binding photonics},
	author={Li, Jing and Li, Aodong and Chen, Yutao and Xiao, Tao and Huang, Renwen and Zhuo, Xiaolu and Guan, Jun and Gao, Zhen and Zhan, Peng and Lu, Minghui and others},
	journal={Advanced Photonics},
	volume={8},
	number={5},
	pages={054002--054002},
	year={2026},
	publisher={Society of Photo-Optical Instrumentation Engineers}
}

@article{huang2011dirac,
	title={Dirac cones induced by accidental degeneracy in photonic crystals and zero-refractive-index materials},
	author={Huang, Xueqin and Lai, Yun and Hang, Zhi Hong and Zheng, Huihuo and Chan, Che Ting},
	journal={Nature Materials},
	volume={10},
	number={8},
	pages={582--586},
	year={2011},
	publisher={Nature Publishing Group UK London}
}

@article{wang2021topological,
	title={Topological one-way large-area waveguide states in magnetic photonic crystals},
	author={Wang, Mudi and Zhang, Ruo-Yang and Zhang, Lei and Wang, Dongyang and Guo, Qinghua and Zhang, Zhao-Qing and Chan, Che Ting},
	journal={Physical Review Letters},
	volume={126},
	number={6},
	pages={067401},
	year={2021},
	publisher={APS}
}

@article{contractor2022scalable,
	title={Scalable single-mode surface-emitting laser via open-Dirac singularities},
	author={Contractor, Rushin and Noh, Wanwoo and Redjem, Walid and Qarony, Wayesh and Martin, Emma and Dhuey, Scott and Schwartzberg, Adam and Kant{\'e}, Boubacar},
	journal={Nature},
	volume={608},
	number={7924},
	pages={692--698},
	year={2022},
	publisher={Nature Publishing Group UK London}
}

@article{li2025symmetry,
	title={Symmetry-Related Large-Area Corner Mode with a Tunable Mode Area and Stable Frequency},
	author={Li, Zhongfu and Li, Shiqi and Yan, Bei and Chan, Hsun-Chi and Li, Jing and Guan, Jun and Bi, Wengang and Xiang, Yuanjiang and Gao, Zhen and Zhang, Shuang and others},
	journal={Physical Review Letters},
	volume={134},
	number={11},
	pages={116607},
	year={2025},
	publisher={APS}
}

@article{wang2025three,
	title={Three-dimensional nonreciprocal transport in photonic topological heterostructure of arbitrary shape},
	author={Wang, Mudi and Zhang, Ruo-Yang and Zhang, Chenyu and Xue, Haoran and Jia, Hongwei and Hu, Jing and Wang, Dongyang and Jiang, Tianshu and Chan, Che Ting},
	journal={Science Advances},
	volume={11},
	number={2},
	pages={eadq9285},
	year={2025},
	publisher={American Association for the Advancement of Science}
}

@article{rechtsman2013photonic,
	title={Photonic Floquet topological insulators},
	author={Rechtsman, Mikael C and Zeuner, Julia M and Plotnik, Yonatan and Lumer, Yaakov and Podolsky, Daniel and Dreisow, Felix and Nolte, Stefan and Segev, Mordechai and Szameit, Alexander},
	journal={Nature},
	volume={496},
	number={7444},
	pages={196--200},
	year={2013},
	publisher={Nature Publishing Group UK London}
}

@article{blanco2016topological,
	title={Topological optical waveguiding in silicon and the transition between topological and trivial defect states},
	author={Blanco-Redondo, Andrea and Andonegui, Imanol and Collins, Matthew J and Harari, Gal and Lumer, Yaakov and Rechtsman, Mikael C and Eggleton, Benjamin J and Segev, Mordechai},
	journal={Physical Review Letters},
	volume={116},
	number={16},
	pages={163901},
	year={2016},
	publisher={APS}
}

@article{hu2025topological,
	title={Topological orbital angular momentum extraction and twofold protection of vortex transport},
	author={Hu, Zhichan and Bongiovanni, Domenico and Wang, Ziteng and Wang, Xiangdong and Song, Daohong and Xu, Jingjun and Morandotti, Roberto and Buljan, Hrvoje and Chen, Zhigang},
	journal={Nature Photonics},
	volume={19},
	number={2},
	pages={162--169},
	year={2025},
	publisher={Nature Publishing Group UK London}
}

@article{gao2020dirac,
	title={Dirac-vortex topological cavities},
	author={Gao, Xiaomei and Yang, Lechen and Lin, Hao and Zhang, Lang and Li, Jiafang and Bo, Fang and Wang, Zhong and Lu, Ling},
	journal={Nature Nanotechnology},
	volume={15},
	number={12},
	pages={1012--1018},
	year={2020},
	publisher={Nature Publishing Group UK London}
}

@article{liu2024high,
	title={High-power electrically pumped terahertz topological laser based on a surface metallic Dirac-vortex cavity},
	author={Liu, Junhong and Xu, Yunfei and Li, Rusong and Sun, Yongqiang and Xin, Kaiyao and Zhang, Jinchuan and Lu, Quanyong and Zhuo, Ning and Liu, Junqi and Wang, Lijun and others},
	journal={Nature Communications},
	volume={15},
	number={1},
	pages={4431},
	year={2024},
	publisher={Nature Publishing Group UK London}
}

@article{yan2025topological,
	title={Topological Dirac-vortex modes in a three-dimensional photonic topological insulator},
	author={Yan, Bei and Qi, Yingfeng and Wang, Ziyao and Meng, Yan and Yang, Linyun and Zhu, Zhen-Xiao and Chen, Jing-Ming and Zhong, Yuxin and Cheng, Min-Qi and Xi, Xiang and others},
	journal={Nature Communications},
	volume={16},
	number={1},
	pages={5659},
	year={2025},
	publisher={Nature Publishing Group UK London}
}

@article{bandres2018topological,
	title={Topological insulator laser: Experiments},
	author={Bandres, Miguel A and Wittek, Steffen and Harari, Gal and Parto, Midya and Ren, Jinhan and Segev, Mordechai and Christodoulides, Demetrios N and Khajavikhan, Mercedeh},
	journal={Science},
	volume={359},
	number={6381},
	pages={eaar4005},
	year={2018},
	publisher={American Association for the Advancement of Science}
}

@article{shao2020high,
	title={A high-performance topological bulk laser based on band-inversion-induced reflection},
	author={Shao, Zeng-Kai and Chen, Hua-Zhou and Wang, Suo and Mao, Xin-Rui and Yang, Zhen-Qian and Wang, Shao-Lei and Wang, Xing-Xiang and Hu, Xiao and Ma, Ren-Min},
	journal={Nature Nanotechnology},
	volume={15},
	number={1},
	pages={67--72},
	year={2020},
	publisher={Nature Publishing Group UK London}
}

@article{zhang2020tunable,
	title={Tunable topological charge vortex microlaser},
	author={Zhang, Zhifeng and Qiao, Xingdu and Midya, Bikashkali and Liu, Kevin and Sun, Jingbo and Wu, Tianwei and Liu, Wenjing and Agarwal, Ritesh and Jornet, Josep Miquel and Longhi, Stefano and others},
	journal={Science},
	volume={368},
	number={6492},
	pages={760--763},
	year={2020},
	publisher={American Association for the Advancement of Science}
}

@article{dikopoltsev2021topological,
	title={Topological insulator vertical-cavity laser array},
	author={Dikopoltsev, Alex and Harder, Tristan H and Lustig, Eran and Egorov, Oleg A and Beierlein, Johannes and Wolf, Adriana and Lumer, Yaakov and Emmerling, Monika and Schneider, Christian and H{\"o}fling, Sven and others},
	journal={Science},
	volume={373},
	number={6562},
	pages={1514--1517},
	year={2021},
	publisher={American Association for the Advancement of Science}
}

@article{yang2022topological,
	title={Topological-cavity surface-emitting laser},
	author={Yang, Lechen and Li, Guangrui and Gao, Xiaomei and Lu, Ling},
	journal={Nature Photonics},
	volume={16},
	number={4},
	pages={279--283},
	year={2022},
	publisher={Nature Publishing Group UK London}
}

@article{chen2025observation,
	title={Observation of chiral emission enabled by collective guided resonances},
	author={Chen, Ye and Wang, Mingjin and Si, Jiahao and Zhang, Zixuan and Yin, Xuefan and Chen, Jingxuan and Lv, Nianyuan and Tang, Chenyan and Zheng, Wanhua and Kivshar, Yuri and others},
	journal={Nature Nanotechnology},
	volume={20},
	number={9},
	pages={1205--1212},
	year={2025},
	publisher={Nature Publishing Group UK London}
}

@article{forbes2024orbital,
	title={Orbital angular momentum lasers},
	author={Forbes, Andrew and Mkhumbuza, Light and Feng, Liang},
	journal={Nature Reviews Physics},
	volume={6},
	number={6},
	pages={352--364},
	year={2024},
	publisher={Nature Publishing Group UK London}
}

@article{bahari2017nonreciprocal,
	title={Nonreciprocal lasing in topological cavities of arbitrary geometries},
	author={Bahari, Babak and Ndao, Abdoulaye and Vallini, Felipe and El Amili, Abdelkrim and Fainman, Yeshaiahu and Kant{\'e}, Boubacar},
	journal={Science},
	volume={358},
	number={6363},
	pages={636--640},
	year={2017},
	publisher={American Association for the Advancement of Science}
}

@article{bahari2021photonic,
	title={Photonic quantum Hall effect and multiplexed light sources of large orbital angular momenta},
	author={Bahari, Babak and Hsu, Liyi and Pan, Si Hui and Preece, Daryl and Ndao, Abdoulaye and El Amili, Abdelkrim and Fainman, Yeshaiahu and Kant{\'e}, Boubacar},
	journal={Nature Physics},
	volume={17},
	number={6},
	pages={700--703},
	year={2021},
	publisher={Nature Publishing Group UK London}
}

@article{hwang2024vortex,
	title={Vortex nanolaser based on a photonic disclination cavity},
	author={Hwang, Min-Soo and Kim, Ha-Reem and Kim, Jungkil and Yang, Bohm-Jung and Kivshar, Yuri and Park, Hong-Gyu},
	journal={Nature Photonics},
	volume={18},
	number={3},
	pages={286--293},
	year={2024},
	publisher={Nature Publishing Group UK London}
}

@article{wang2009observation,
	title={Observation of unidirectional backscattering-immune topological electromagnetic states},
	author={Wang, Zheng and Chong, Yidong and Joannopoulos, John D and Solja{\v{c}}i{\'c}, Marin},
	journal={Nature},
	volume={461},
	number={7265},
	pages={772--775},
	year={2009},
	publisher={Nature Publishing Group UK London}
}

@article{ren2019metasurface,
	title={Metasurface orbital angular momentum holography},
	author={Ren, Haoran and Briere, Gauthier and Fang, Xinyuan and Ni, Peinan and Sawant, Rajath and H{\'e}ron, S{\'e}bastien and Chenot, S{\'e}bastien and V{\'e}zian, St{\'e}phane and Damilano, Benjamin and Br{\"a}ndli, Virginie and others},
	journal={Nature Communications},
	volume={10},
	number={1},
	pages={2986},
	year={2019},
	publisher={Nature Publishing Group UK London}
}

@article{gao2025discontinuous,
	title={Discontinuous orbital angular momentum metasurface holography},
	author={Gao, Xinyue and Yu, Zhipeng and Yao, Jing and Mu, Xinyang and Shi, Yuzhi and Lai, Puxiang and Li, Bo and Song, Qinghua},
	journal={Nature Communications},
	volume={16},
	number={1},
	pages={10688},
	year={2025},
	publisher={Nature Publishing Group UK London}
}

@article{gao2025topology,
	title={Topology-imprinting in nonlinear metasurfaces},
	author={Gao, Jiannan and Barati Sedeh, Hooman and Tsvetkov, Dmitrii and Pires, Danilo Gomes and Vincenti, Maria Antonietta and Xu, Yun and Kravchenko, Ivan and George, Renee and Scalora, Michael and Feng, Liang and others},
	journal={Science Advances},
	volume={11},
	number={24},
	pages={eadv5190},
	year={2025},
	publisher={American Association for the Advancement of Science}
}

@misc{SM,
	note = {See Supplemental Material for numerical simulations, sample fabrication, experimental measurements, coupled-mode theory, selection rule derivation and verification, numerical realization of the C=2 CDC, and robustness analyses.}
}

@article{liberal2017near,
	title={Near-zero refractive index photonics},
	author={Liberal, I{\~n}igo and Engheta, Nader},
	journal={Nature Photonics},
	volume={11},
	number={3},
	pages={149--158},
	year={2017},
	publisher={Nature Publishing Group UK London}
}

@article{fan2003temporal,
	title={Temporal coupled-mode theory for the Fano resonance in optical resonators},
	author={Fan, Shanhui and Suh, Wonjoo and Joannopoulos, John D},
	journal={Journal of the Optical Society of America A},
	volume={20},
	number={3},
	pages={569--572},
	year={2003},
	publisher={Optical Society of America}
}

@article{chen2024multiple,
	title={Multiple Brillouin zone winding of topological chiral edge states for slow light applications},
	author={Chen, Fujia and Xue, Haoran and Pan, Yuang and Wang, Maoren and Hu, Yuanhang and Zhang, Li and Chen, Qiaolu and Han, Song and Liu, Gui-geng and Gao, Zhen and others},
	journal={Physical Review Letters},
	volume={132},
	number={15},
	pages={156602},
	year={2024},
	publisher={APS}
}

@article{skirlo2015experimental,
	title={Experimental observation of large Chern numbers in photonic crystals},
	author={Skirlo, Scott A and Lu, Ling and Igarashi, Yuichi and Yan, Qinghui and Joannopoulos, John and Solja{\v{c}}i{\'c}, Marin},
	journal={Physical Review Letters},
	volume={115},
	number={25},
	pages={253901},
	year={2015},
	publisher={APS}
}

@article{liu2022topological,
	title={Topological Chern vectors in three-dimensional photonic crystals},
	author={Liu, Gui-Geng and Gao, Zhen and Wang, Qiang and Xi, Xiang and Hu, Yuan-Hang and Wang, Maoren and Liu, Chengqi and Lin, Xiao and Deng, Longjiang and Yang, Shengyuan A and others},
	journal={Nature},
	volume={609},
	number={7929},
	pages={925--930},
	year={2022},
	publisher={Nature Publishing Group UK London}
}

@article{liu2025photonic,
	title={Photonic axion insulator},
	author={Liu, Gui-Geng and Mandal, Subhaskar and Xi, Xiang and Wang, Qiang and Devescovi, Chiara and Morales-P{\'e}rez, Antonio and Wang, Ziyao and Yang, Linyun and Banerjee, Rimi and Long, Yang and others},
	journal={Science},
	volume={387},
	number={6730},
	pages={162--166},
	year={2025},
	publisher={American Association for the Advancement of Science}
}

@article{qin2025topological,
	title={Topological radiation from vortex masers},
	author={Qin, Haoye and Xiang, Rongrong and Jafargholi, Amir and Zhang, Zhe and Fleury, Romain},
	journal={Nature Communications},
	volume={16},
	number={1},
	pages={10750},
	year={2025},
	publisher={Nature Publishing Group UK London}
}

@article{ma2019topological,
	title={Topological phases in acoustic and mechanical systems},
	author={Ma, Guancong and Xiao, Meng and Chan, Che Ting},
	journal={Nature Reviews Physics},
	volume={1},
	number={4},
	pages={281--294},
	year={2019},
	publisher={Nature Publishing Group UK London}
}

@article{lee2018topolectrical,
	title={Topolectrical circuits},
	author={Lee, Ching Hua and Imhof, Stefan and Berger, Christian and Bayer, Florian and Brehm, Johannes and Molenkamp, Laurens W and Kiessling, Tobias and Thomale, Ronny},
	journal={Communications Physics},
	volume={1},
	number={1},
	pages={39},
	year={2018},
	publisher={Nature Publishing Group UK London}
}

\newpage

\onecolumngrid
\begin{center}
	{\bfseries END MATTER}
\end{center}
\vspace{0.5em}
\twocolumngrid

\noindent\emph{Coupled-mode theory of the CDC.---}
To provide a clear theoretical explanation of the emergence of large-area vortex states in the CDC, we apply a simple coupled-mode theory (CMT)~\cite{fan2003temporal,chen2024multiple}. We begin with the weak-coupling limit, in which the coupling between the CES and the DBSs can be treated as a perturbation to the eigenmodes of the uncoupled subsystems. To model this regime, we consider a PEC partition in the air layer between the CI and DM regions and open apertures in the partition, as illustrated in Fig.~4(a) (see Sec.~S1 of SM for details~\cite{SM}). The aperture width $\Delta$ controls the modal overlap and therefore provides a tuning parameter for the CI--DM hybridization strength, ranging from the nearly decoupled limit to progressively stronger coupling. The CMT for hybridization between CES and QBSs is given in Sec.~S2 of SM~\cite{SM}.

To align the theory with the vortex states realized in the CDC, we work in a vorticity basis for the DBSs. Specifically, the isolated Dirac cavity hosts two orthogonal dipolar modes $|p_x\rangle$ and $|p_y\rangle$, which are degenerate at frequency $\omega_0$. We therefore introduce a vorticity basis by defining the counter-rotating superpositions $|\psi_\pm\rangle=(|p_x\rangle\pm i|p_y\rangle)/\sqrt{2}$. Together with the CES mode $|\psi_e\rangle$, we choose a three-mode basis $(|\psi_e\rangle,|\psi_+\rangle,|\psi_-\rangle)$, as schematized in Fig.~4(b). In this basis, the general effective Hamiltonian reads
\begin{equation}
	H_{\rm eff}=
	\begin{pmatrix}
		\omega_e & g_1(\Delta) & g_2(\Delta) \\
		g_1^\ast(\Delta) & \omega_d+\delta_+ & \kappa \\
		g_2^\ast(\Delta) & \kappa^\ast & \omega_d+\delta_-
	\end{pmatrix},
	\label{eq:Heff_general}
\end{equation}
where $\omega_e$ and $\omega_d$ are the uncoupled CES and DBSs frequencies, $\delta_\pm$ denote small onsite splittings within the DBSs, $\kappa$ accounts for mixing between the two vorticity channels, and $g_{1,2}(\Delta)$ describe the $\Delta$-controlled CI--DM coupling strength. In the ideal $C_{4}$-symmetric cavity, the DBSs are degenerate and orthogonal to each other. We therefore set $\delta_\pm\simeq0$ and $\kappa\simeq0$. Furthermore, focusing on the CES closest in frequency to the DBSs, we consider $\omega_e \simeq \omega_d \equiv \omega_0$, leading to
\begin{equation}
	H_{\rm eff}\approx
	\begin{pmatrix}
		\omega_0 & g_1(\Delta) & g_2(\Delta) \\
		g_1^\ast(\Delta) & \omega_0 & 0 \\
		g_2^\ast(\Delta) & 0 & \omega_0
	\end{pmatrix}.
	\label{eq:Heff_minimal}
\end{equation}
By solving Eq.~(\ref{eq:Heff_minimal}), we obtain three eigenmodes. The eigenmode at $\omega_1=\omega_0$ has eigenvector $|\psi_1\rangle=\frac{1}{G}(g_2|\psi_+\rangle-g_1|\psi_-\rangle)$, where $G=\sqrt{|g_1|^2+|g_2|^2}$. The other two eigenmodes are split into levels at $\omega_2=\omega_0+G$ and $\omega_3=\omega_0-G$, with eigenvectors $|\psi_2\rangle=\frac{1}{\sqrt{2}}\left(|\psi_e\rangle+\frac{g_1^*}{G}|\psi_+\rangle+\frac{g_2^*}{G}|\psi_-\rangle\right)$ and $|\psi_3\rangle=\frac{1}{\sqrt{2}}\left(|\psi_e\rangle-\frac{g_1^*}{G}|\psi_+\rangle-\frac{g_2^*}{G}|\psi_-\rangle\right)$, respectively. Among them, when the weights of $|\psi_+\rangle$ and $|\psi_-\rangle$ are unequal (that is, $|g_1|\ne|g_2|$), these eigenmodes acquire a net vorticity, and the vorticity of $|\psi_1\rangle$ is opposite to that of $|\psi_2\rangle$ and $|\psi_3\rangle$ (more calculation details are provided in Sec.~S2 of SM~\cite{SM}).

\begin{figure}
    \includegraphics[width=0.5\textwidth]{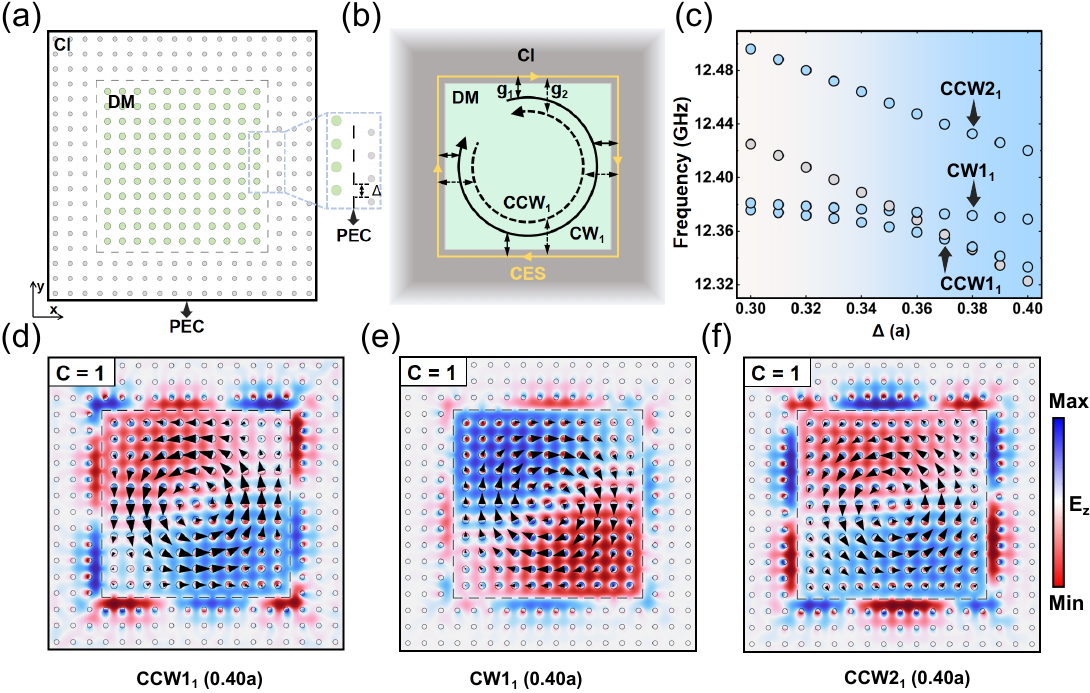}
    \caption{Coupled-mode theory of the CDC. (a) Full-wave simulated structure in which the CI--DM hybridization is tuned by the aperture width $\Delta$, given in units of the lattice constant $a$. (b) Schematic of the coupled-mode theory of three modes in (a): one CES (yellow branch) couples to two degenerate counter-rotating cavity basis states at $\omega_0$ through coupling amplitudes $g_1$ and $g_2$, both controlled by $\Delta$. (c) Eigenfrequencies versus $\Delta$, showing coupling-induced splitting as the effective CI--DM hybridization strength increases with $\Delta$ (background shading). Blue circles mark the three hybridized modes, whereas grey circles denote nearby CES modes that do not participate in the CES--DBSs hybridization. (d--f) Representative simulated out-of-plane electric-field distributions $E_z$ at $\Delta=0.40a$ for the three large-area vortex modes marked in (c). Two CES-hybridized modes share the same circulation ((d,f)), whereas the remaining mode shows opposite circulation ((e)). Black arrows denote the Poynting vector.\label{fig4}}
\end{figure}

Next, we perform full-wave simulations to verify the theoretical predictions based on CMT by sweeping $\Delta$ and tracking the eigenfrequencies (Fig.~4(c)). In our geometry, a large $\Delta$ corresponds to a large effective coupling strength and we find that the three hybridized states are non-degenerate (blue circles in Fig.~4(c)). The middle eigenmode remains close to 12.37~GHz over a broad range of $\Delta$, whereas the other two eigenmodes are at higher and lower frequencies, respectively. The corresponding field distributions are shown in Fig.~4(d--f). For the mode in Fig.~4(e), the field forms a large-area clockwise vortex pattern inside the cavity. In contrast, for the modes in Fig.~4(d) and Fig.~4(f), these two modes also show large-area vortex patterns, while their phase distributions indicate vorticities opposite to that of the middle eigenmode. These full-wave results are consistent with the coupled-mode analysis. Overall, the CMT model clarifies that the large-area bulk vortices cannot emerge in the Dirac cavity alone; rather, they emerge as hybridization-induced chiral superpositions of an extended, symmetry-degenerate dipolar basis, with the CES acting as an asymmetry-breaking channel that lifts the degeneracy and selects handedness. For $C=2$, two chiral edge channels hybridize with the same cavity doublet, and diagonalizing the enlarged coupled-mode problem yields four non-degenerate vortex modes (numerical results in Sec.~S2 of SM~\cite{SM}).

The CMT successfully characterizes how the hybridized bulk vortex modes arise. More importantly, it also reveals that the CI--DM coupling is not arbitrary but is constrained by a rotational selection rule. The coupling coefficients appearing in Eqs.~(1) and (2) represent projected CI--DM hybridization amplitudes between a bulk vortex sector and a CES boundary harmonic. For a square CDC with $C_4$ symmetry, this amplitude can be written as
\[
g_{m\ell}
=
\langle
\psi_{\rm CES}^{(m)}
|
\hat V
|
\psi_{\rm DM}^{(\ell)}
\rangle ,
\]
where $m$ labels the boundary winding number of the CES and $\ell$ labels the effective OAM sector of the Dirac-cavity mode. Under a $\pi/2$ rotation, this matrix element transforms as
\[
g_{m\ell}
\rightarrow
e^{i(\ell-m)\pi/2}g_{m\ell}.
\]
A nonzero CI--DM hybridization therefore requires
\[
\ell-m=4N,
\qquad
N\in\mathbb Z.
\]
This condition defines the selection rule of the CDC, according to which only CES harmonics and bulk vortex sectors belonging to the same $C_4$ rotational class can hybridize. Thus, the CMT framework accounts for the degeneracy lifting once coupling is allowed, while the symmetry constraint determines which CI--DM coupling channels can be nonzero. A full derivation and full-wave verification of this selection rule are provided in Sec.~S3 of the SM~\cite{SM}.

\noindent\emph{Robustness against symmetry-preserving defects.---}
Moreover, we test robustness under a symmetry-preserving local perturbation. We remove four alumina cylinders (black boxes) inside the cavity while maintaining both $x$- and $y$-mirror symmetry, so that the $p_x$ and $p_y$ remain degenerate. We then perform both full-wave simulations and near-field measurements on the perturbed structure. The vortex states remain observable in the presence of the defect, exhibiting only small frequency shifts (Fig.~5(a,b)), which confirms that the CDC is robust against symmetry-preserving defects. We present results for two vortex modes with opposite handedness (CW$_1$ and CCW$_1$) to demonstrate this robustness across different vorticities.

\begin{figure}[htbp]
    \includegraphics[width=0.5\textwidth]{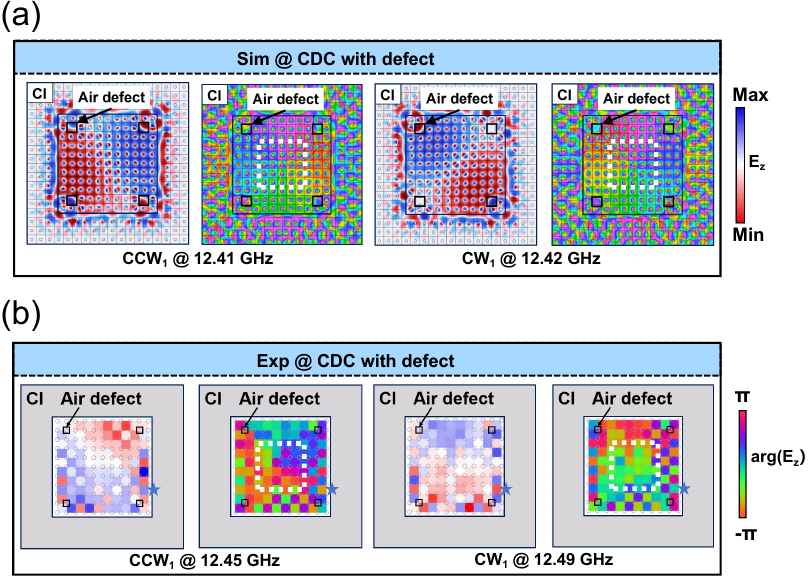}
    \caption{(a,b) Simulated (a) and measured (b) field distributions and phases for two vortex modes in the presence of symmetry-preserving defects (black boxes). The modes remain observable with only small frequency shifts. The blue star marks the point source, and the white dashed contour indicates the closed loop used to evaluate the phase winding from $\arg(E_z)$.\label{fig5}}
\end{figure}

\end{document}